\documentclass[sigconf,nonacm,screen]{acmart}

\usepackage{xcolor}
\usepackage{booktabs}
\usepackage{tabularx}
\usepackage{placeins}
\usepackage{colortbl}
\usepackage{tikz}
\usetikzlibrary{arrows.meta,calc}

\begin{document}
\title{How Many Speak for the Tool? Community Evaluations of AI Coding Tools on r/vibecoding}

\titlenote{Preprint, December 2026. This manuscript
has not yet been peer-reviewed.}

\author{Michael Achmann-Denkler}
\affiliation{%
  \institution{University of Regensburg}
  \department{Media Informatics}
  \city{Regensburg}
  \country{Germany}
}
\author{Clara Helmig}
\affiliation{%
  \institution{University of Regensburg}
  \department{Digital Humanities}
  \city{Regensburg}
  \country{Germany}
}
\author{Christian Wolff}
\affiliation{%
  \institution{University of Regensburg}
  \department{Media Informatics}
  \city{Regensburg}
  \country{Germany}
}

\begin{abstract}
Online communities are one place where people learn which AI coding tools to
use. We ask what the advice a community gives about these tools consists
of, and whose experience it rests on. Using a locally run open-weight
language model, checked against a human-adjudicated reference, we link evaluations in a
corpus of 399,346 r/vibecoding comments to a named tool, an aspect, and an
author, and extract reported tool choices. Speed was praised across tools,
whereas evaluations of cost and access differed most between tools and were over-represented in criticism of tools people reported moving away from or advised against. Across 21
tools, net sentiment tracked how often a tool was named as a destination
rather than an origin ($\rho=.78$). Verdicts on the most-discussed tools
rested on thousands of authors and kept their sign when each author counted
once; in the long tail, a handful of authors often supplied most
evaluations, which neither a thread nor a summary reveals. For most tools,
the most active evaluators were more positive than other authors, so
counting evaluations rather than people makes the community look more
enthusiastic than its members. For studies and summaries that read opinion
from online communities, whom they count is thus part of what they measure.
\end{abstract}

\acmConference[WebSci '27]{19th ACM Web Science Conference}{May 2027}{Singapore}
\acmYear{2027}
\acmISBN{}
\acmDOI{}

\maketitle

\section{Introduction}
\label{sec:intro}

In February 2025, Andrej Karpathy coined the term \textit{vibe coding} for
a way of programming in which developers express their intentions in
natural language and delegate much of the implementation to an AI system
\cite{Karpathy2025VibeCoding}. The term quickly became more than a description of
a specific workflow. The subreddit r/vibecoding was created only days later,
and subsequent research documents disagreement over what counts as vibe
coding, when it is appropriate, and how much control programmers should
retain \cite{Sarkar2025-zi,Pimenova2025-fi,Chou2026-ko}. Beyond these
debates, vibe coding confronts practitioners with a practical question: which
of a fast-changing set of AI tools to use.

Vibe coding takes place within a rapidly evolving ecosystem of AI tools, in which practitioners select, combine, and switch between tools based on their capabilities, costs, and usage constraints \cite{Pimenova2025-fi,Chou2026-ko}. These decisions are informed not only by individual experiences but also by those shared in online communities, where developers learn about tools, assess their capabilities, and form expectations about their usefulness \cite{Cheng2024-iw}. Online communities thus constitute part of the information infrastructure through which practitioners navigate the AI-assisted programming ecosystem. The evaluations shared within these communities also circulate beyond their original contexts: Reddit licenses its content to AI developers \cite{Google2024-reddit,OpenAI2024-reddit}, while generative search systems such as Reddit Answers selectively retrieve and synthesise community contributions, shaping which perspectives reach users \cite{Goyal2026-wl}.

Yet little is known about what this community advice consists of. Qualitative
research documents how vibe coding is practised and what practitioners value
in their tools, including quality, cost, speed, context handling, and
suitability for a task
\cite{Sarkar2025-zi,Pimenova2025-fi,Chou2026-ko,Kobiella2026-ff,Li2026-vu}.
Computational studies analyze discourse about AI programming tools and
generative AI at scale \cite{Meem2026-ei,Bong2026-dg,Pessianzadeh2026-tacl}.
Still open is which properties distinguish tools, how evaluations relate to
the tools people move to or recommend, and whether a verdict rests on many
contributors or a few: counted by comments or posts, a verdict voiced by five prolific accounts looks like one voiced by five hundred.

We ask what the advice a community gives about AI coding tools consists of 
and on whose experience it rests on. Aspect-based sentiment analysis (ABSA)
identifies which aspects of an entity a text evaluates and classifies the
sentiment toward each aspect \cite{Hua2024-vs}. A single comment can, for
example, praise a tool's speed and criticize its cost. We classify each
evaluation in r/vibecoding as positive, negative, mixed, or neutral
and link it to the named tool and the comment's author.
We relate these evaluations to reported moves and
recommendations and compare estimates that count each evaluation with
estimates that give each author equal weight within a tool.

\begin{description}
\item[RQ1] Which AI coding tools do contributors evaluate in r/\allowbreak vibecoding, and what do they praise or criticize about them?
\item[RQ2] How do evaluations differ when tools are named as origins or
destinations of reported moves or recommendations, and how does overall
tool sentiment relate to the balance of incoming and outgoing choices?
\item[RQ3] How concentrated are tool evaluations among contributors, and
how does estimated sentiment change when each contributor receives equal
weight within a tool?
\end{description}

We address these questions by distant-reading the public discussion in
r/vibecoding. After cleaning, the analysis corpus
contains 399,346 comments posted between 10 February 2025 and 8 June 2026 (UTC).
We treat these comments as trace data \cite{Howison2011-ty} of what
participants express, evaluate, and report, and release our code, prompts,
and label-only datasets.\footnote{\label{fn:repo} \url{https://github.com/michaelachmann/vibecoding-tool-evaluations} \newline The repository also documents model settings, robustness checks, and
detailed validation results referred to in the paper.}
Cost and access set tools apart (RQ1), and evaluations tracked reported
choices (RQ2). Whose experience the advice rests on has two answers (RQ3):
Verdicts on the most-discussed tools rested on thousands of authors, those
on less-discussed tools often on a handful, and for most tools the most
active evaluators were more positive than other authors. Whether a study
counts evaluations or the people who write them thus shapes what it finds
a community thinks.

\section{Related Work}
\label{sec:related}

\subsection{Evaluating AI Coding Tools in Practice}
\label{sec:practice}

Karpathy introduced \textit{vibe coding} for programming by prompting a model
and accepting its changes without reviewing the diffs
\cite{Karpathy2025VibeCoding}. Subsequent studies show that the term is
contested. Participants disagree about its boundaries, and practitioners in
these studies varied in how they inspected, accepted, and debugged generated
code \cite{Pimenova2025-fi,Chou2026-ko}; the experienced programmers observed
by Sarkar and Drosos continued to test outputs and intervene manually
\cite{Sarkar2025-zi}. We therefore study r/vibecoding as discourse in a
self-named community, without attributing the label to each participant.

These studies also document how practitioners repeatedly choose among tools and
models, and identify the criteria they weigh. Pimenova et al.\ report concerns
about cost, conversational memory, latency, and output quality, and describe
practitioners trying alternative models \cite{Pimenova2025-fi}. Chou et al.\
distinguish interfaces from the underlying models and report model choices
shaped by budget, speed, trust, and task, including switching models when one
fails to resolve a problem \cite{Chou2026-ko}. Tool use further differs by
development stage and technical background \cite{Kobiella2026-ff} and by role,
task, and organisational constraints \cite{Li2026-vu}. Closest to the level of
individual tools, Lyu et al.\ code the attitudes expressed towards specific
aspects in 361 Visual Studio Code Marketplace reviews of 32 coding assistants
\cite{Lyu2025-ux}. Baltes et al.\ show that developers on Reddit and Hacker
News also discuss costs borne by others, such as the review burden of
inadequately reviewed AI-generated contributions \cite{Baltes2026-slop}.

Together, these studies identify \emph{which} properties practitioners
consider and offer individual examples of evaluations accompanying choices,
such as switching models after a failure \cite{Chou2026-ko} or abandoning an
assistant over price or value \cite{Lyu2025-ux}. They do not estimate how
evaluations of specific aspects differ between tools across a community, nor
relate these evaluations systematically to reported choices. We address both
questions by analyzing a large corpus of community discussions.

\subsection{Measuring Public Discourse about AI}
\label{sec:discourse}

Computational studies have begun to analyze this discourse at scale. Meem et
al.\ combine thematic analysis of Hacker News threads on vibe coding with
comment-level sentiment scores, and describe a progression from early optimism
through skepticism and fatigue towards responsible integration, during which
the share of positive comments rose \cite{Meem2026-ei}. Bong et al.\ code co-occurrences of programming tasks, tools, and evaluations in a corpus of 70,853 Reddit posts and comments on AI programming tools, identifying output quality, reliability, speed, token limits, and cost as recurring evaluation criteria 
\cite{Bong2026-dg}. Beyond programming, Pessianzadeh et al.\ classify trust and distrust towards generative AI in over 230,000 posts from 39 subreddits \cite{Pessianzadeh2026-tacl}. In their data, competence, familiarity, and
reliability are the most frequent dimensions of trust, unreliability, and
incompetence, those of distrust, and personal experience is the most frequent
reason for either.

These studies show that discourse about AI can be analyzed at scale, and some
code several categories per comment or post
\cite{Bong2026-dg,Pessianzadeh2026-tacl}. Their reported measures, however,
do not pair each named tool with the property evaluated and the polarity of
that evaluation: an overall sentiment score cannot resolve a comment that
praises one tool's speed and criticises another's price. Coding schemes also
limit what can be observed. The trust and distrust dimensions of Pessianzadeh
et al.\ include no category for price or access
\cite[Table~1]{Pessianzadeh2026-tacl}, although practitioner accounts include
cost among their criteria \cite{Pimenova2025-fi,Chou2026-ko,Bong2026-dg}.

Two methodological traditions support a finer unit of analysis. Tabassum et
al.\ annotate software mentions in Stack Overflow text as named entities
\cite{Tabassum2020-pc}, and aspect-based sentiment analysis links an
evaluation to an aspect, an optional target expression, and a polarity
\cite{Pontiki2014-ad,Pontiki2016-er}. We adapt this representation to named
tools and their properties, and record reported tool choices (moves,
intentions to try a tool, and recommendations) as a second observable signal;
actual adoption lies outside the analysis. Because each evaluation remains
linked to its source comment, evaluations can also be grouped by author,
which raises the question of whose judgments a community's discourse
represents.

\subsection{Community Advice and Whose Judgments Count}
\label{sec:whose-judgments}

Developers interviewed by Cheng et al.\ described using accounts shared in
online communities to calibrate their trust in AI coding tools and to decide
whether to try them \cite{Cheng2024-iw}, and Pessianzadeh et al.\ find
personal experience to be the most frequent reason given for trust or
distrust \cite{Pessianzadeh2026-tacl}. Online communities are one place where
such experiences are shared, and several developments shape how far they
travel. Six months after ChatGPT's release, weekly posting on Stack Overflow
was about 25\% below its estimated use \cite{delRioChanona2024-kn},
reducing one free, public source of programming knowledge. Google and OpenAI
announced partnerships giving them access to Reddit content through its Data
API \cite{Google2024-reddit,OpenAI2024-reddit}, and Reddit Answers synthesizes
retrieved posts and comments into a single response, tending to select
top-level and higher-scoring comments \cite{Goyal2026-wl}.

What a community’s discourse represents, however, depends in part on who contributes and how often. In online peer-production systems, a small fraction of users accounts for much of the activity \cite{Wilkinson2008-rg}. Prolific and one-time contributors on Twitter
differed in what they posted and how \cite{Mustafaraj2011-vm}, and hyperactive users on Facebook accounted for a disproportionate share of comments, with their contribution varying substantially across posts \cite{Papakyriakopoulos2020-dt}. Differences between contributor groups also extend to evaluative discourse: in Pessianzadeh et al.'s data, trust outweighed distrust in posts attributed to technology-industry professionals, with the reverse for the general public \cite{Pessianzadeh2026-tacl}. In online reviews, the self-selection of early
reviewers can bias ratings \cite{Li2008-ss}, and hotel review distributions
are consistent with strategic posting by interested parties
\cite{Mayzlin2014-pr}. Computational studies of AI discourse nonetheless
report shares of comments or posts \cite{Bong2026-dg,Pessianzadeh2026-tacl},
and Meem et al.\ note that they did not track unique contributors, so that
repeated participation may shape their results \cite{Meem2026-ei}. Less is
known about what unequal participation does to verdicts on specific objects:
for which tools a verdict changes when each contributor counts once, and in
which direction. Goyal et al.\ audit which comments generative search selects
\cite{Goyal2026-wl}; we ask what the comments it selects from represent.

\textit{Research gap.}
Any aggregate view of a community, whether formed by a reader skimming
threads or by a system summarizing them, is likely to reflect how often a judgment is voiced rather than how many people voice it.
Yet, to our knowledge, no study has combined three perspectives within one
community: which properties distinguish tools in comparative evaluations, how
these evaluations relate to the tools people report moving to or from,
trying, or recommending, and how many contributors stand behind each verdict
and whether the most active differ from the rest. We therefore link each evaluation to a tool, a property, and its author.

\section{Data and Methods}
\label{sec:methods}

\subsection{Corpus Construction}
\label{sec:corpus}

We obtained submissions and comments from r/vibecoding through the Arctic Shift Reddit archive.\footnote{\url{https://github.com/ArthurHeitmann/arctic_shift}} Of 442,603 exported comments, we retained the first record per comment identifier whose body was neither a deletion nor a removal placeholder and contained at least three words: 399,346 comments in 31,064 threads, posted between 10 February 2025 and 8 June 2026 (UTC).

The comment is our unit of analysis. Models received the submission and ancestor comments as context for resolving references, but statements made only in that context were not attributed to the focal author. To limit repeated contributions, we case-folded comment text and collapsed whitespace, then kept the earliest copy of each resulting text per known author (396,027 comments; Section~\ref{sec:analysis-strategy}).

\subsection{Computational Operationalisation}
\label{sec:operationalisation}
\begin{figure}[t]
  \centering
  \includegraphics[width=\columnwidth]{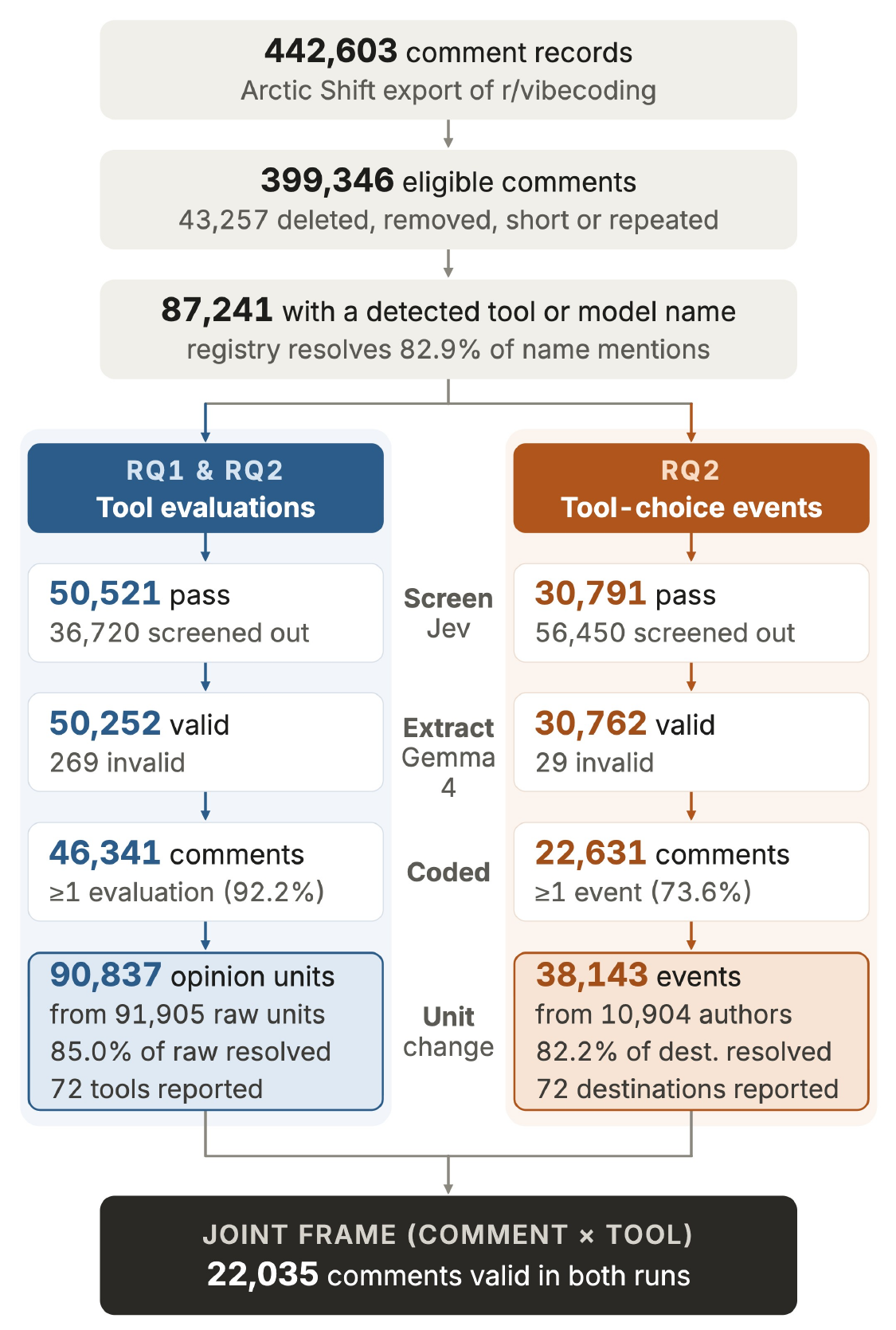}
  \caption{Overview of the computational measurement pipeline,
    including entity extraction, task-specific screening,
    structured extraction, and entity resolution.}
  \label{fig:pipeline}
  \Description{Flow diagram of the measurement pipeline. Of 399,346 comments, named-entity extraction finds candidate tool or model names in 87,241. Two binary screens pass 50,521 comments to aspect-based sentiment extraction and 30,791 to tool-choice extraction. An entity registry then maps the extracted names to canonical tools and models.}
\end{figure}

We operationalised the research questions using three instruments: Named-entity extraction, aspect-based sentiment analysis (ABSA), and the extraction of reported tool-choice events, combined in a cascade of generative extraction, binary screening, and entity resolution (Figure~\ref{fig:pipeline}). All three extraction tasks ran on a local GPU with Gemma~4~31B~IT, a language model with publicly available weights. Prompts, coding manuals, and further technical details are in our repository (footnote~\ref{fn:repo}).

\textit{Named-entity extraction.}
Building on software-related named-entity recognition \cite{Tabassum2020-pc}, we prompted Gemma to extract explicit names of tools and models used in AI-assisted software development. We distinguish software \emph{tools}, such as Cursor or Claude Code, from the \emph{models} they build on, such as Claude Opus or Gemini; an entity registry, our curated lookup table from name variants to tools and models (below), assigns each name to one type. Throughout, \emph{tool} refers to the former. Our analyses concern tools; models enter only the counts of named entities and a brief comparison at the end of Section~\ref{sec:results-aspects}.
Gemma returned name strings in structured JSON; we retained names mapped to spans in the focal comment, which identified candidate names in 87,241 comments. These names served as supplied candidates for the two downstream instruments.

\begin{figure}[t]
  \centering
  \includegraphics[width=.7\columnwidth]{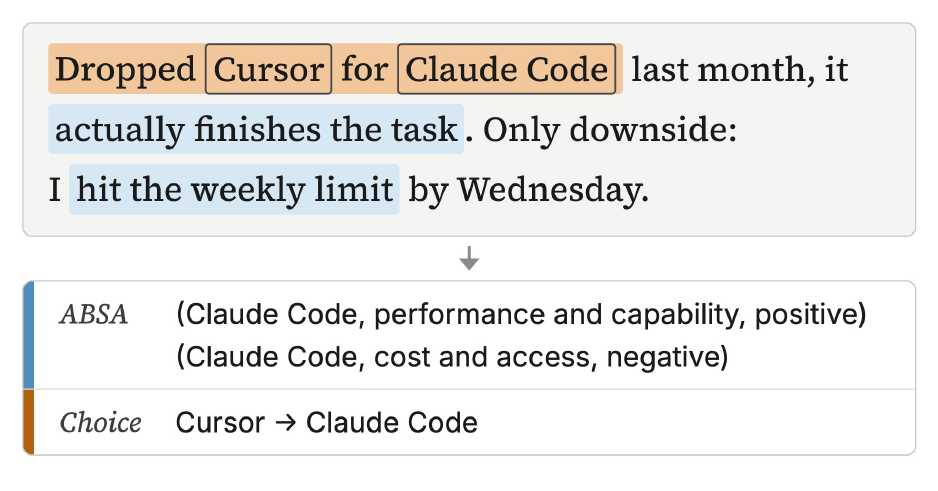}
  \caption{A synthetic comment coded with both instruments.}
  \label{fig:instrument-example}
  \Description{A Reddit-style comment reads: ``Dropped Cursor for Claude
    Code last month, it actually finishes the task. Only downside: I hit the
    weekly limit by Wednesday.'' The phrase ``Dropped Cursor for Claude
    Code'' is highlighted in orange; ``actually finishes the task'' and ``hit
    the weekly limit'' are highlighted in blue. An arrow points to the coded
    output. ABSA: (Claude Code, performance and capability, positive) and
    (Claude Code, cost and access, negative). Choice: Cursor to Claude Code.}
\end{figure}

\textit{Aspect-based sentiment analysis.}
Following the SemEval ABSA tasks \cite{Pontiki2014-ad,Pontiki2016-er}, we represented each evaluation as a tuple of a supplied target, an aspect, and a polarity (positive, negative, mixed, or explicitly neutral). Bare statements of use, subscriptions, factual pricing, switching, and recommendations without an evaluative property did not count as evaluations (Figure~\ref{fig:instrument-example}). Drawing on concerns reported in qualitative studies of vibe coding \cite{Pimenova2025-fi,Sarkar2025-zi}, we coded seven aspects: performance and capability, context and memory, speed and latency, cost and access, user experience and workflow, general appraisal (overall judgements without a specific property), and other. (An initial scheme of ten aspects also separated quality from capabilities, cost from rate limits, and privacy from other; we merged these after annotation disagreements, without independent validation.) Cost and access thus covers price and value for money as well as usage allowances, rate limits and throttling; ``access'' refers only to these usage limits, not to whether a tool is available to someone at all.

\textit{Reported tool choices.}
We coded stated moves between tools, explicit intentions to try alternatives, and recommendations directing others towards tools, including recommendations made in reply to requests for alternatives. Each event records an origin and a destination where the comment supports them (Figure~\ref{fig:instrument-example}); either may be unspecified. Origins are rare in the reference and are extracted less reliably than destinations (Table~\ref{tab:measurement-validation}). We therefore use origins only together with destinations, in events naming both endpoints, and do not compare tools by origin counts alone. The instrument captures expressed choices, not verified adoption. Distinguishing stated moves from recommendations proved unreliable in our pilot annotation, so the instrument does not separate them.

\textit{Task-specific screening.}
To reduce generative inference, two zero-shot binary screens using Jev
(\texttt{typesafe/jev-1.14-20261014}), a proprietary decision model that
scores a binary question between zero and one, restated the inclusion and
attribution rules of each instrument. At a threshold of .5, fixed before
reference scoring, the ABSA screen retained 50,521 (57.9\%) and the
tool-choice screen 30,791 (35.3\%) of the 87,241 comments with candidate
names; rejected comments received empty predictions. Against the adjudicated
references, weighted validation recall was $.872$ (95\% CI $[.805,.932]$) for
ABSA and $.791$ $[.652,.925]$ for tool choice. Gemma failed on 269 and 29
screened-in comments (treated as missing).

\textit{Prompts and inference.}
Each extraction prompt uses the coding manual of the corresponding
development study as the model's instructions \cite{Chew2023-qp}.
ChatGPT converted each manual into an initial prompt and, following the
recommendation to use a language model to give feedback on prompts
\cite{Tornberg2024-bp}, proposed revisions from disagreements with the
development reference; we accepted revisions that brought the prompt closer
to the manual and rejected item-specific exceptions. The named-entity prompt
includes 12 annotated comments from the prompt-development sample
(Section~\ref{sec:measurement-validation}), the tool-choice prompt 15
annotated comments from its development study, and the ABSA prompt only
synthetic boundary cases. Gemma ran in vLLM with unquantised weights,
greedy decoding, and output constrained to a JSON schema, as recommended
for LLM annotation \cite{Ziems2024-css,Tornberg2024-bp}.

\textit{Entity resolution.}
The entity registry maps names, after Unicode, case, and spacing
normalization, to \emph{canonical entities}, the tools and models we count
as distinct, and records providers and model families. Family-level
summaries group versions within families but keep named variants such as
Claude Opus and Claude Sonnet apart. GPT Terra (versions 5.6 and 6.1, as
the model was updated during the project) proposed mappings for the 12,873
distinct names in order of frequency, until the registry resolved 85\% of
ABSA evaluations. We reviewed the proposals for the most
frequent names, which cover about 82\% of ABSA evaluations, and accepted
the remaining schema-valid proposals without item-level review. The final
registry resolves 83\% of name mentions and 82\% of named
destinations; unresolved names are excluded from tool-level analyses. Because
resolution followed frequency, tool-level counts are least complete in the
long tail.

\subsection{Human Annotation and Measurement Validation}
\label{sec:measurement-validation}

\begin{table}[t]
  \centering
  \caption{Pre-adjudication human agreement and extraction performance.
    Set-based $\alpha$ uses MASI distance. ABSA and tool-choice $F_1$ use
    inverse inclusion weights. $\Delta F_1$ is Claude Opus 5.5 minus Gemma,
    with paired 95\% thread-bootstrap intervals.
    } 
  \label{tab:measurement-validation}
  \footnotesize
  \setlength{\tabcolsep}{3pt}
\begin{tabularx}{\columnwidth}{
  @{}>{\raggedright\arraybackslash}X c c c r@{}
}
  \toprule
              & $\alpha$    & \multicolumn{2}{c}{Model $F_1$}
                         & $\Delta F_1$ \\
  Measurement & Human & Gemma & Opus & [95\% CI] \\
  \midrule

  \multicolumn{5}{@{}l}{\textit{Named entities} (400 random items, 2 humans)} \\
  Tool and model names
    & .652 & .840 & .824 & $-.015\,[-.045,.013]$ \\

  \midrule
  \multicolumn{5}{@{}l}{\textit{ABSA} ($\alpha$: 400 items, 2 humans | $F_1$: 398/400 items, Human + Sol)} \\
  Evaluation presence
    & .632 & .838 & .857 & $+.019\,[-.001,.038]$ \\
  Evaluated target
    & .587 & .819 & .839 & $+.019\,[-.003,.042]$ \\
  Target--aspect
    & .471 & .667 & .718 & $+.052\,[\hphantom{-}.021,.083]$ \\
  Target--sentiment
    & .540 & .766 & .793 & $+.027\,[-.004,.057]$ \\
  Complete tuple
    & .430 & .641 & .694 & $+.052\,[\hphantom{-}.018,.087]$ \\

  \midrule
  \multicolumn{5}{@{}l}{\textit{Tool choice} ($\alpha$: 400 items, 2 humans | $F_1$: 400 items, Human + Sol)} \\
  Destination
    & .557
    & .729
    & .739
    & $+.009\,[-.029,.050]$ \\
  Directed event
    & .504
    & .643
    & .692
    & $+.049\,[\hphantom{-}.009,.089]$ \\
  \bottomrule
\end{tabularx}
\end{table}

Table~\ref{tab:measurement-validation} reports human agreement and model
performance. Following recommended practice for LLM annotation
\cite{Tornberg2024-bp}, we kept data for prompt development apart from data
for evaluation. For named entities, the first author coded 150 comments for
prompt development, and both coders annotated a separate random sample of 400
comments (144 name--comment pairs in 90 positive comments) for agreement and
evaluation. For ABSA and tool choice, a \emph{development study} with two
coders estimated human agreement and guided prompt development, and a
\emph{validation study} of new comments, not used for prompt development,
evaluated the prompts, fixed beforehand.

The two human coders are authors of this study, with
backgrounds in media informatics and computational social science as well as in
digital humanities. They were trained on synthetic examples in a custom
annotation interface and coded independently; after each round,
disagreements and ambiguities in the guidelines were discussed, and the
first author adjudicated.

\textit{Development studies.} In each development study, both coders
annotated 400 comments, 320 with supplied candidates and 80 without. Coders
could only evaluate supplied targets. 

\textit{Validation studies.} For ABSA and tool choice, we drew 400 comments each with supplied candidates, disjoint by comment, thread, and text from development, and sampled by screening score (320 at or above $.5$, 80 below). We weighted scores to 74,583 eligible comments for ABSA and 80,594 for tool choice. Validation
scores cover the full pipeline and thus include comments the screen wrongly
rejected. The first author and GPT-6.1 Sol coded independently using the respective manuals.
With sources masked, the first author resolved 250 ABSA and 151 tool-choice
disagreements. Agreements carried through without review. For ABSA,
human--Sol $\alpha$ was $.382$ for evaluation presence and MASI $\alpha$
was $.306$ for full opinion sets using ten aspects. We projected the
adjudicated labels to seven aspects.\footnote{On the development comments with valid annotations from both human coders, MASI $\alpha$ for complete opinion sets was $.400$ with ten aspects and $.430$ after merging them into seven.}
The paired
comparison uses 398 after one Gemma failure and one Opus refusal.
For tool choice, corresponding $\alpha$
values were $.436$ for event presence and $.445$ for endpoint pairs.
A directed match requires agreement on both endpoints.


\subsection{Local Model and Comparison with Claude Opus}
\label{sec:computational-resources}
We ran all extraction with Gemma for three reasons. First, cost: on one
96\,GB GPU, the three passes took about 56 hours and used about 41\,kWh,
without API charges. At standard, uncached per-request rates, the same
workload would have cost about US\$4,500 with GPT Sol and about US\$9,300 with Claude Opus 5.5 (10 December 2026
rates). Second, reproducibility: fixed open weights can be rerun, whereas a
hosted model may be updated or retired \cite{Tornberg2024-bp}. The screening step, the only
proprietary one, cost US\$11.65, and we release both screening scores for
every candidate-positive comment so that extraction can be rerun on the same
screened set. Third, the corpus-scale labels come from neither OpenAI nor Anthropic, whose coding agents are the most discussed in the corpus and whose models might  favour their own provider's products \cite{Dubash2026-sp}.

To document what this choice costs in accuracy, we compared Gemma with
Claude Opus 5.5 on all three extraction tasks using the same task prompts,
comment text, context, and, where applicable, screening decisions. Opus took
no part in building the reference labels. We estimated paired differences on
2,000 thread bootstrap resamples (Table~\ref{tab:measurement-validation}).
The interval for name extraction included zero. Opus scored higher on
target--aspect pairs, complete ABSA tuples, and directed tool-choice events,
with intervals above zero. We accept this gap in exchange for lower cost and reproducibility.

\subsection{Analytical Strategy}
\label{sec:analysis-strategy}

\textit{Shared conventions.}
We count each combination of comment, canonical entity, and aspect, with
its sentiment, as one \emph{evaluation}, and each distinct pair of origin and
destination entity within a comment, either of which may be missing, as one
\emph{tool-choice event}. Analyses use the deduplicated corpus and only
comments whose author is known; mention counts also include comments whose
author is unavailable. To keep prolific authors from dominating, each author
has equal weight within a cell (a tool, tool--aspect, tool--month, or role):
we compute each author's proportion and average across authors, which we
call \emph{author-weighted}. Net sentiment is the share of positive minus the
share of negative evaluations, both computed over all evaluations, including
mixed (4.5\%) and neutral ones. We report a tool or destination only if
it rests on at least 50 evaluations or events from at least 20
authors. Confidence intervals come from 2,000 bootstrap resamples of whole
discussion threads; each resample keeps the original author weights and
computes both sides of a contrast. Because we analyze nearly all retrievable
comments rather than a sample, these intervals do not estimate sampling
error; they show how much a result depends on particular threads.

\textit{Thread themes.}
To describe what the subreddit discusses beyond tools, we modelled the
opening submissions of the 30,663 threads with a submission record using
BERTopic \cite{Grootendorst2022-bertopic} with $k$-means clustering, which
assigns every thread; comments inherit their thread's topic. Among 16
configurations, we selected by $c_v$ coherence \cite{Roder2015-coherence},
subject to a minimum topic diversity ($k=25$, all-mpnet-base-v2). The first
author grouped the topics into six themes, which are descriptive context and
were not validated against human coding.

\textit{Procedures by research question.}
For RQ1, mentions count once per comment and canonical entity, and aspect
and sentiment proportions are computed within each tool, overall, by aspect,
and by month. For RQ2, role contrasts use comments that pass both screens with valid outputs from both
extractors, joining evaluations and events by comment and canonical entity
and excluding events whose endpoints resolve to the same entity;
within-tool comparisons require 20 distinct authors per group. Across tools,
we report Spearman's $\rho$ between net sentiment and directional balance,
with a 5,000-sample tool-level bootstrap interval and a permutation test.
To describe the association, we assigned these tools to
types after inspecting it, following Kobiella et al.'s distinction between
chat interfaces, local development assistants, and cloud development
environments, which we call app builders \cite{Kobiella2026-ff}; we split
local assistants by primary interface into AI editors and coding agents.
For
RQ3, we report each tool's number of authors and the shares of its
evaluations from its most active one and five authors, and compare net
sentiment per evaluation with the author-weighted estimate, counting the
tools for which author weighting lowers or raises it. All results describe
associations in the captured discourse.

\section{Results}
\label{sec:results}

\subsection{What the Subreddit Discusses}
\label{sec:results-overview}

Judging tools is a small but recurring part of a community that mostly
discusses vibe coding itself and the software built with it. The deduplicated corpus contains 396,027 comments in 30,683 threads, all but eight by 77,760 known authors. We grouped the threads into six hand-named themes based on their opening submissions (Section~\ref{sec:analysis-strategy}; Table~\ref{tab:themes}). Threads about vibe coding as a practice (what it is,
whether it counts as programming, and how to learn it) drew the most
discussion, with 26.7\% of comments. Showcases of projects, such as games,
mobile apps, and media tools, opened the most threads (22.2\%) but drew
fewer comments per thread. Choosing tools and comparing models, editors, and
plans (15.6\% of comments), entrepreneurship and paid work (13.2\%),
application design and engineering, including backends and security
(12.2\%), and coding agents and prompting (11.2\%) account for most of the
rest, much of which concerns building, shipping, and selling software.

\begin{table}[t]
  \centering
  \caption{Thread themes. Shares of the 30,683 threads, of their 396,027
    comments, and of the comments that evaluate a tool or report a tool
    choice, in percent. Comments inherit the theme of their thread.}
  \label{tab:themes}
  \footnotesize
  \setlength{\tabcolsep}{3pt}
  \begin{tabular*}{\columnwidth}{@{\extracolsep{\fill}}l r r r r@{}}
    \toprule
    Theme & Threads & Comments & Evaluating & Choice \\
    \midrule
    Vibe coding as a practice          & 16.2 & 26.7 & 16.8 & 13.1 \\
    Projects and application domains   & 22.2 & 16.5 &  6.4 &  5.8 \\
    Tool selection and pricing         & 16.4 & 15.6 & 43.4 & 50.2 \\
    Entrepreneurship and paid work     & 12.6 & 13.2 &  5.1 &  3.7 \\
    Application design and engineering & 13.9 & 12.2 & 12.9 & 14.0 \\
    Coding agents and prompting        & 15.2 & 11.2 & 13.0 & 11.5 \\
    Unclassified or no submission      &  3.5 &  4.7 &  2.4 &  1.6 \\
    \bottomrule
  \end{tabular*}
\end{table}

The constructs of our research questions are rare in single comments but
widespread across discussions. A tool or model is named in 21.9\% of comments,
an evaluation of a registry-resolved tool appears in 7.3\%, and a reported tool choice in
5.7\%, but 59.7\%, 33.0\%, and 26.0\% of threads contain at least one of
each; larger threads are more likely to contain any signal. Evaluations were
densest in threads about tool selection and pricing (20.5 evaluating comments
per 100 comments, against 7.3 overall), yet most evaluating comments (56.6\%)
appeared in threads on other themes. Of the 77,760
known authors, 16.9\% evaluated a tool at least once;
Section~\ref{sec:results-concentration} examines how unevenly they are distributed

Claude Code, Anthropic's command-line coding agent, and Cursor, an
AI-assisted code editor, were the most frequently named tools (12,021 and
11,111 comments), followed by Codex, OpenAI's coding agent (6,949), and
ChatGPT (6,301). Many comments named Claude without specifying a product or a
model; the registry treats these as a separate entity, \emph{Claude
(unspecified)} (18,009 comments). Mention counts show which tools are
discussed, not how widely they are used; our repository describes the other
tools we name.

\subsection{RQ1: What Contributors Praise and Criticise}
\label{sec:results-aspects}

Contributors praised tools mostly for speed and in general terms, and
criticised them for context handling, cost, and capability; tools differed
most on cost and access. Unless stated otherwise, we report
\emph{author-weighted} shares, in which each author counts once per tool
(Section~\ref{sec:analysis-strategy}). Overall, 62.9\% of evaluations were
positive and 31.7\% negative. These shares rest on 50,956 evaluations of registry-resolved software tools. Before deduplication, Gemma extracted 91,905 opinion tuples from 46,341 comments; the remainder concerned models, names without a registry match, or repeated text. The 72 tools that met the reporting floors (at
least 50 evaluations from at least 20 authors) received 91.4\% of them.

\begin{figure}[t]
  \centering
  \includegraphics[width=\columnwidth]{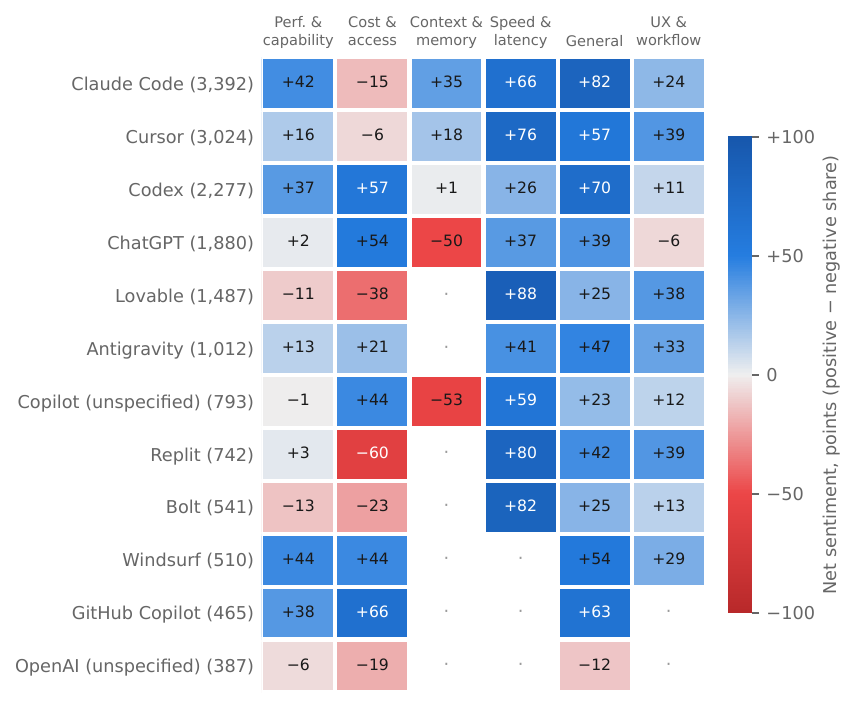}
  \caption{Net sentiment (positive minus negative share, in points) by tool
  and aspect for the 12 tools with the most contributing authors, given in
  parentheses. Each author has equal weight within a cell. Blank cells fall
  below 50 evaluations or 20 authors. The residual \emph{other} category is
  omitted (Section~\ref{sec:operationalisation}). Entities marked
  ``(unspecified)'' collect mentions that name no specific product.}
  \Description{Heat map of net sentiment for twelve tools across six aspects,
  from red (mostly negative) through grey to blue (mostly positive). Speed
  and user experience are mostly blue. Cost and access ranges from red for
  Replit and Lovable to blue for Codex and GitHub Copilot.}
  \label{fig:net-aspect}
\end{figure}

Performance and capability was the most frequently evaluated aspect: on
average, 40.1\% of an author's evaluations of a tool concerned it, followed by
general appraisals (25.7\%) and cost and access (15.9\%). Speed and latency
(82.3\% positive) and general appraisals (77.2\%) were mostly praised.
Context and memory (43.2\% negative), cost and access (37.1\%), and
performance and capability (33.5\%) drew the most criticism.
How accurately the model recovers complete evaluations differs by aspect:
against the validation reference, $F_1$ ranged from $.555$ for user
experience and workflow to $.754$ for speed and latency.
Figure~\ref{fig:net-aspect} shows that speed was praised for nearly every
tool. Net sentiment for user experience and workflow was positive for nine
of the ten tools that met the reporting thresholds, ranging from $-6$ points
for ChatGPT to $+39$ for Cursor and Replit. Cost and access varied most
across tools, from $-60$ points for Replit and $-38$ for Lovable to $+57$
for Codex and $+66$ for GitHub Copilot.

Claude Code and Codex, the two coding agents named most often, show how
tools that are judged alike on what they can do can still differ on cost.
Performance and capability accounted for 42.7\% of Claude Code evaluations
and 47.6\% of Codex evaluations, and among authors who evaluated this aspect,
the negative shares were similar (24.7\% and 26.5\%). On cost and access,
however, 56.5\% of evaluations of Claude Code were negative (725 authors),
against 20.6\% for Codex (585 authors). On speed and latency, Codex drew more
criticism (36.7\% negative against 16.4\%).

Models, which we otherwise leave aside, drew a further 26,176 evaluations from 9,455 authors, and cost and access set them apart as well: on this aspect, model families with publicly released weights, such as GLM, Qwen, and DeepSeek, had a net sentiment of $+77$ points (445 authors), against $-14$ for the Claude, Gemini, GPT, and Grok families together and $-54$ for Claude Opus. Across all aspects, these families were evaluated more favourably ($+47$ against $+21$).

\subsection{RQ2: Evaluations and Reported Tool Choices}
\label{sec:results-choice}

Comments that report a tool choice praise the destination and criticise the origin, and across tools, the better a tool's evaluations, the more often it is named as a destination rather than an origin. Reported tool
choices combine accounts of moving to or trying another tool with
recommendations of a tool to others. We call the tool moved to or recommended
the \emph{destination} and, where the comment names it, the tool moved away from or advised against the \emph{origin} (Section~\ref{sec:operationalisation}). The model
identified 38,143 such events in 22,631 comments before deduplication. Claude Code was named as a
destination by the most authors (2,044), ahead of Claude (unspecified),
Cursor, and Codex.

\textit{Evaluations in the same comment.}
For 22,035 comments, the model returned valid output for both evaluations and
tool choices, and 16,653 of them contained a choice (73.6\% of all comments
with a detected choice). We compare evaluations of a tool by its role in the
comment: destination, origin, another tool in a comment with a choice, or a
tool in a comment without a choice, which serves as the \emph{baseline}. The
destination and origin roles use only events that name both endpoints.
Destinations were evaluated positively in 89.0\% of their evaluations,
against 66.2\% at baseline, a difference of 22.8 percentage points (95\%
interval 20.9--24.7). Origins were evaluated negatively in 77.2\% of their
evaluations, against 27.7\% at baseline (difference 49.5 points,
47.3--51.7). Other tools in comments with a choice fell in between (56.5\%
positive, 36.5\% negative). The intervals were nearly the
same when we resampled authors instead of discussion threads.

These contrasts do not merely reflect which tools are named in which role.
Every tool with enough authors (at least 20 in the role and at baseline) was
evaluated more negatively as an origin than at baseline (17 tools; median
difference 45 points) and more positively as a destination (19 tools; median
23 points). Because one model labelled both evaluations and roles, shared errors may enlarge the contrasts. In the validation sample, where the model's destination and origin contrasts were 17.0 and 49.8 points, replacing its role labels with the adjudicated tool-choice labels while keeping its evaluations reduced them to 13.9 and 38.3 points. The destination contrast also
reflects how people recommend: Lovable had a net sentiment of $+78$ points as a destination against $+3$ overall.

Cost and access, the aspect on which evaluations differed most in RQ1, was
over-represented in criticism of origins: 25.0\% of negative evaluations of
origins concerned it, against 18.5\% at baseline, while performance and
capability, still the largest category, fell from 50.0\% to 36.1\%.

\begin{figure}[t]
  \centering
  \includegraphics[width=\columnwidth]{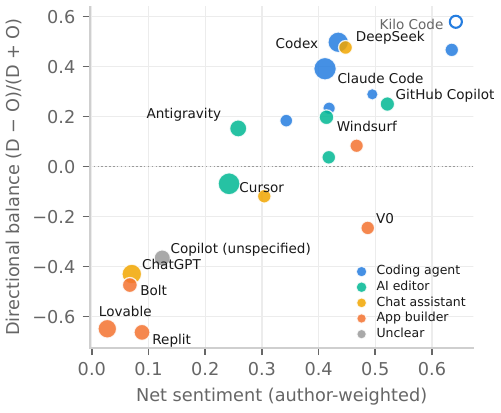}
  \caption{Net sentiment against directional balance for the 21 tools meeting
  the reporting floors with at least 40 authors in events naming both
  endpoints (Spearman's $\rho=.78$). Point area increases with the number of evaluating authors, and colour marks the tool type. The hollow point
  (Kilo Code) has concentrated authorship.}
  \Description{Scatter plot: tools with higher net sentiment, such as Codex and
  Claude Code, are named more often as destinations, while Lovable, Replit,
  Bolt, and ChatGPT are named more often as origins. Coding agents cluster at
  the top, app builders at the bottom left.}
  \label{fig:rq2}
\end{figure}

\textit{Association across tools.}
For each tool, we count the authors who name it as a destination ($D$) and
as an origin ($O$) in events naming both endpoints, and summarise the
direction of these choices as its \emph{directional balance}, $(D-O)/(D+O)$,
which ranges from $-1$ (named only as an origin) to $+1$ (named only as a
destination). Claude Code ($D-O=+257$ authors) and Codex ($+255$) were named
as destinations by the most additional authors; Lovable ($-214$), ChatGPT
($-119$), and Replit ($-118$) were named more often as origins. Among the 21
tools that met the reporting floors and were named by at least 40 authors
across both roles ($D+O \geq 40$), the more favourably a tool was evaluated,
the more often it was named as a destination rather than an origin
(Spearman's $\rho=.78$, 95\% interval .45--.94, permutation $p<.001$;
Figure~\ref{fig:rq2}). The association is not simply built in by comments
that both evaluate a tool and report a choice: with net sentiment computed
only from comments outside the tool-choice screen, $\rho$ was $.73$. Nor
does it depend on Kilo Code, the only one of the 21 tools with concentrated
authorship ($\rho=.75$ without it; Section~\ref{sec:results-concentration}).
We therefore read the association across tools as a pattern in the
community's evaluations, and the contrasts within comments partly as a
feature of how people report and recommend choices.

Figure~\ref{fig:rq2} shows directional balance for app builders, coding
agents, AI editors, and chat interfaces, the four tool types defined in
Section~\ref{sec:analysis-strategy}.
All seven coding agents were named more often as destinations than as
origins, and four of the five app builders more often as origins. App
builders were named as destinations by 169 authors and as origins by 573.
Few authors reported moving from an agent to an app builder (8, against 170
in the opposite direction), and the asymmetry appeared in 2025 as in 2026.

\subsection{RQ3: Who Supplies the Evaluations}
\label{sec:results-concentration}
The tools behind the results above are judged by hundreds or thousands of
authors, but in the long tail \cite{Anderson2004-gh} an apparent verdict often rests on a handful.
Across most tools, the most active evaluators were more positive than the
typical author.

\begin{figure}[t]
  \centering
  \includegraphics[width=\columnwidth]{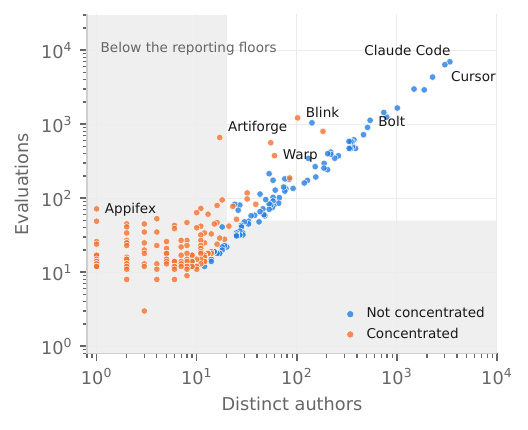}
  \caption{Evaluations against distinct authors for all 228 software tools
  (log scales). The grey area lies below the reporting floors. Orange marks
  concentrated tools, where one author supplies at least 25\% or five authors
  at least 50\% of evaluations.}
  \Description{Scatter plot of evaluations against distinct authors. Tools
  with few authors, mostly in the grey area, are almost all orange; a few,
  such as Artiforge, have hundreds of evaluations from fewer than 20
  authors.}
  \label{fig:rq3}
\end{figure}

Claude Code received 7,000 evaluations from 3,392 authors; its five most
active authors supplied 9.8\% of them (Table~\ref{tab:rq3}). Blink received 1,222 evaluations
from 102 authors, half of them from five authors. We call a tool
\emph{concentrated} when one author supplies at least 25\% of its
evaluations or five authors supply at least 50\%
(Section~\ref{sec:analysis-strategy}). Ten of the 72 tools above the
reporting floors were concentrated, none of them among the 12 tools in
Figure~\ref{fig:net-aspect}, and only Kilo Code among the 21 tools in
Figure~\ref{fig:rq2}. Below the floors lies a long tail of 156 tools that
together received 8.6\% of the evaluations of software tools. There,
concentration was the rule: 128 of these tools were concentrated, and 17
were evaluated by a single author (Figure~\ref{fig:rq3}). Even a high
evaluation count could rest on one voice: Artiforge received 662
evaluations, 97.3\% of them from one of its 17 authors.

Counting authors rather than evaluations mostly lowered a tool's verdict,
because a tool's most active evaluators were usually more positive than its
other evaluators (Table~\ref{tab:rq3}). Author-weighted net sentiment was
lower than net sentiment per evaluation for 51 of the 72 tools and higher for
20 (median change $-3.1$ points), and lower for 8 of the 10 concentrated tools
(median $-17$ points); Blink, Warp, and Kilo Code remained positive but fell
by about 20 points or more. Over all tools together, 68.4\% of evaluations were
positive and 26.7\% negative when each evaluation counts once, against
62.9\% and 31.7\% when each author counts once per tool. Bolt was the clearest exception: its most active
evaluators were critics, and its verdict rose by 16 points. Extraction error
may differ between frequent and occasional authors, which we did not
validate separately.

For the most-discussed tools, the shift reached ten points (Cursor) without
changing the sign, although Claude Code fell just below Codex. The sign
changed only for Bolt and Famous.ai, neither of them concentrated: without
any single author dominating, the more active authors tipped a verdict near
zero.

\begin{table}[t]
  \centering
  \caption{Concentration and weighting for the three most-discussed tools and
    the tools discussed in the text. Top~5: share of evaluations from the five
    most active authors. Net sentiment in points, counting each evaluation or
    each author once. $^\ast$Concentrated.}
  \label{tab:rq3}
  \footnotesize
  \setlength{\tabcolsep}{3pt}
  \begin{tabular*}{\columnwidth}{@{\extracolsep{\fill}}l r r r r r@{}}
    \toprule
    & & & & \multicolumn{2}{c}{Net sentiment} \\
    \cmidrule(l){5-6}
    Tool & Evaluations & Authors & Top 5 (\%) & Per eval. & Per author \\
    \midrule
    Claude Code             & 7,000 & 3,392 &  9.8 & $+48$ & $+41$ \\
    Cursor                  & 6,392 & 3,024 &  6.9 & $+34$ & $+24$ \\
    Codex                   & 4,343 & 2,277 &  3.1 & $+47$ & $+43$ \\
    \midrule
    Bolt                    & 1,131 &   541 & 14.3 & $-9$ & $+7$ \\
    Famous.ai               &   114 &    43 & 31.6 & $+11$ & $-7$ \\
    \midrule
    Kilo Code$^\ast$        &   803 &   183 & 55.4 & $+83$ & $+64$ \\
    Blink$^\ast$            & 1,222 &   102 & 50.0 & $+96$ & $+74$ \\
    Warp$^\ast$             &   377 &    60 & 77.7 & $+90$ & $+63$ \\
    Artiforge$^\ast$        &   662 &    17 & 98.2 & $+99$ & $+82$ \\
    \bottomrule
  \end{tabular*}
\end{table}

Weighting each evaluation by its comment's Reddit score (upvotes minus downvotes), as archived about 36 hours after posting, shifted net sentiment by a median of 5.3 points and raised the number of concentrated long-tail tools from 128 to 142 of 156. Evaluations by a tool's five most active authors had slightly lower scores than others.

\section{Discussion}
\label{sec:discussion}

Our findings bear on three questions: whose experience community verdicts rest on (RQ3), what role cost plays in them (RQ1, RQ2), and how reliably language models can measure such opinion.

\subsection{Who Speaks for the Tool}
\label{sec:disc-voices}

That online participation is concentrated is known \cite{Wilkinson2008-rg,Yang2022-tw}; our results show where it matters (Section~\ref{sec:results-concentration}). The most-discussed tools were judged by thousands of authors and kept their sign when each author counted once, whereas in the long tail a few accounts, sometimes one, defined how a tool appeared. Concentration is
thus a property of particular tools rather than of the forum as a whole.
Its direction matters as well. Because a tool's most active evaluators
were usually more positive than its other evaluators, counting evaluations
overstated approval for most tools (51 of 72). The shift was small on
average but large for concentrated tools, and for Bolt and Famous.ai it
changed the sign without any single author dominating. A study counting
evaluations in this corpus would find 68.4\% of them positive; counting
each author once per tool gives 62.9\%. Upvotes did not correct for this: a
tool's five most active authors received slightly fewer upvotes than others.

Why the most active evaluators were more positive, our data cannot settle.
Continued users may keep writing about a tool while dissatisfied ones move on, as many reported choices suggest; affiliated accounts may promote
it \cite{Mayzlin2014-pr}; or extraction errors may differ between frequent
and occasional authors (Section~\ref{sec:disc-measurement}). Either way,
estimates that count evaluations reflect who chooses to write and how
often \cite{Li2008-ss}, not how many people hold a view.

Studies that read opinion from online communities should therefore report
three quantities for each verdict: the number of distinct authors, the
share supplied by the most active authors, and the estimate with each
author counted once alongside the estimate per comment. All three require
attaching each evaluation to an author. Readers face a version of the same
problem. Developers consult online communities when deciding whether to
try a tool \cite{Cheng2024-iw}, but on Reddit they meet evaluations thread
by thread. A prolific account can appear in many of these threads, and a
reader forming an impression across them is unlikely to notice that many
comments come from few people. The problem carries over when discourse is
aggregated. Reddit Answers favours top-level and higher-scoring comments
\cite{Goyal2026-wl}; our results suggest that the skew begins before any
selection, since for most tools even a summary that represented comments
faithfully would overstate approval. Such summaries could report how many
distinct contributors stand behind them.

\subsection{Cost and Access in Tool Evaluations}
\label{sec:disc-cost}

Qualitative studies list cost among practitioners' concerns
\cite{Pimenova2025-fi,Chou2026-ko}. In our data, evaluations tracked
reported choices: the more favourably a tool was evaluated, the more often
it was named as a destination rather than an origin. Cost was the aspect
that most separated tools, and it was over-represented in criticism of tools named as origins. Because we observe evaluations next to reported
choices rather than reasons for choosing, this shows what contributors
foreground, not why they choose or whether verdicts precede moves; but what
they foreground is what others read when they turn to the community for
advice.

Cost may also matter beyond the choice between tools. Programming has long
been learnable without paying for help: from open-source code, free
tutorials, and above all Stack Overflow, whose public answers became a
shared resource for programmers. Since the release of ChatGPT, posting there
has declined \cite{delRioChanona2024-kn}. Where help with programming comes
from AI tools instead, it comes with a price and usage limits, which may
shape not only which tool someone uses but how much they can build with it;
practitioners already report rate limits interrupting their work
\cite{Pimenova2025-fi}. Paid access is unequal: in UK transaction data, paid
AI subscriptions were about 1.8 times as common in the top as in the bottom
earnings quintile \cite{Datta2026-whopays}, and computing educators raise
the same concern \cite{Prather2024-hype}. If vibe coding persists, who can
afford these tools may come to shape who can build software. Our corpus
records concerns about price and limits, not who paid for a tool or could
afford one.

A further, exploratory pattern may connect to this. App builders were
mostly named as origins and coding agents as destinations
(Section~\ref{sec:results-choice}). Such moves can mark a project stage,
from prototyping in a builder to refining in a local tool
\cite{Chou2026-ko,Kobiella2026-ff}, or a path on which newcomers, for whom
price may weigh more, start in a builder and later move on
\cite{Kobiella2026-ff}. We did not measure programming experience, and our
labels combine moves, intentions, and recommendations; whether price and
usage limits decide who continues beyond prototyping remains open.

\subsection{Measuring Opinion with Language Models}
\label{sec:disc-measurement}

Human agreement fell as labels combined more elements, from $\alpha=.632$
for evaluation presence to $.430$ for complete ABSA tuples
(Table~\ref{tab:measurement-validation}). ABSA has mostly been developed on
product and service reviews \cite{Hua2024-vs}; in B2B software feedback,
expert agreement fell from $F_1=.61$ for aspect categories to $.35$ for
complete triplets with exact target spans, and the best fine-tuned model
reached $.56$ \cite{Fehle2025-b2b}. Gemma's complete-tuple $F_1$ of $.641$,
on supplied names, should be read against what human coders achieve on such
tasks \cite{Chew2023-qp,Tornberg2024-bp}, not against perfect agreement.

For our findings, what matters is whether errors differ between the groups
we compare: even accurate LLM annotations can distort or reverse downstream
comparisons \cite{Baumann2025-llmh}. Pooled across tools, the model and the
reference were close (28.6\% and 27.3\% of target--sentiment pairs
negative). Within comparisons, errors can align with the contrast: with
reference role labels, the RQ2 contrasts within comments shrank but
persisted, and the association across tools held without comments from the
tool-choice screen (Section~\ref{sec:results-choice}). Gemma performed worst
on user experience and workflow, which the two human coders also applied
very differently; as low human agreement tends to coincide with low model
performance \cite{Pangakis2025-hl}, model error and an unclear category
cannot be separated there.

Two features of our validation design limit what it can show. First,
samples drawn by comment contain too few comments from any tool's most
active authors to compare error rates between frequent and occasional
authors. The concentration measures in RQ3 depend only on detection and
resolution, but the direction of the weighting shift is exposed: if Gemma
read frequent authors' comments as more positive than they are, part of
that shift would be an artefact. A sample stratified by author activity
could test this. Second, Sol served as second coder, and exposure to model
suggestions can pull references towards the model
\cite{Schroeder2025-hitl}. Coding was independent and adjudication masked,
but agreements entered without review, and with low human--Sol agreement
($\alpha=.382$ and $.436$) many items were settled by one adjudicator
choosing between their own reading and Sol's. We therefore read validation
scores as agreement with a human--Sol reference; the two-human $\alpha$
values involve no model labels. Our case illustrates why validation should target the comparisons a study makes, not only the labels it produces \cite{Baumann2025-llmh}.

\section{Limitations and Future Work}

The corpus represents discourse in one subreddit over a bounded period, not
all programmers or all people who practise vibe coding. We also do not know
who contributes or who reads: contributors' programming experience is not
observed, and that the discussion informs others' tool choices rests on prior
work rather than on audience data. Comments are not independent observations
of unique people; author weighting addresses this within tools, but active
threads may still shape aggregate patterns. Submissions serve as context
rather than units of analysis, and cleaning excludes very short comments.
Tool mentions do not measure market share, evaluations do not establish
objective tool quality, and reported tool choices, which include
recommendations, do not verify behaviour.

We analysed tools rather than the models they build on: one model is reached through several tools, and comments naming Claude or Gemini often leave open whether the application or the model is meant. Verdicts on models, which account for a third of resolved evaluations, are left to future work. 

All results rest on one model's labels, used without correction;
Section~\ref{sec:disc-measurement} discusses what their validation can and
cannot show. The registry resolved names in order of frequency, so the long
tail, where we find concentration, rests on the least complete counts.
Supplied entity candidates may also influence which tools coders notice.

Future work could apply our aspect scheme and coding manuals to other
subreddits and platforms, to compare what different communities value in AI
coding tools and whether concentration in the long tail generalises. Surveys
of contributors and readers could show their programming experience, who
draws on the discussion when choosing tools, and, combined with transaction
data, who is priced out. Experiments could examine whether
showing contributor counts changes how readers and AI systems weigh
community advice.

\section{Ethical Considerations}

We analysed public comments from an archive without interacting with
contributors. We report
aggregates and quote no comments. To support
reuse, we release code, prompts, coding manuals, and labels
(footnote~\ref{fn:repo}), but no comment text or usernames beyond 27
comments used as prompt examples. The labels carry Reddit comment
identifiers and keyed author pseudonyms so that the analyses can be
reproduced; because the archive links identifiers to usernames, this trades
some anonymity for reproducibility, which we accept for a non-sensitive topic
and public data.

\section{Conclusion}

We asked what community advice about AI coding tools consists of and whose experience it rests on. In r/vibecoding, cost and access set tools apart, evaluations tracked reported choices, and verdicts on less-discussed tools often rested on a handful of authors whose voices raised approval. Studies and platforms that report community opinion should therefore show how many authors stand behind a verdict.

\bibliographystyle{ACM-Reference-Format}
\bibliography{bibliography}

\end{document}